\documentclass[journal,a4paper]{IEEEtran}
\usepackage[T1]{fontenc}
\usepackage{amsmath,bm}
\usepackage{newtxtext}
\usepackage[cmintegrals]{newtxmath}
\usepackage{siunitx}
\usepackage{graphicx,booktabs,array,multirow}
\usepackage{pifont}
\usepackage{cite}
\usepackage{xcolor}
\usepackage{url}
\usepackage[hidelinks]{hyperref}
\graphicspath{{figures/}}

\newcommand{\us}{\,\si{\micro\second}}
\newcommand{\ms}{\ensuremath{\,\mathrm{ms}}}
\newcommand{\pps}{\ensuremath{\,\mathrm{pps}}}
\newcommand{\cmark}{\ding{51}}
\newcommand{\xmark}{\ding{55}}
\newcommand{\calib}{\textsuperscript{\dag}}

\begin{document}
\title{Modeling the Dynamic Response of a Local Auditory-Nerve Population to Cochlear-Implant Pulse Trains: From a Heterogeneous Stochastic Model to Differentiable Personalized Encoding}

\author{Binwen~Liu%
\thanks{B. Liu is with the Institute of Artificial Intelligence and Robotics, Xi'an Jiaotong University, Xi'an 710049, China (e-mail: \href{mailto:liubinwen@stu.xjtu.edu.cn}{\nolinkurl{liubinwen@stu.xjtu.edu.cn}}).}}

\markboth{}%
{Liu: Dynamic Response of a Local Auditory-Nerve Population to CI Pulse Trains}

\maketitle

\begin{abstract}
Cochlear implants (CIs) stimulate the auditory nerve with charge-balanced biphasic pulse trains, and the neural response evoked by the same coding strategy differs greatly across pulse rates and levels because of refractoriness, facilitation and accommodation, spike-rate adaptation, and parameter differences among the fibers under one electrode. We model the local population of auditory-nerve fibers (ANFs) under a single stimulating electrode. Each fiber is a stochastic exponential integrate-and-fire (EIF) neuron with a four-component dynamic threshold; 1000 heterogeneous fibers form a population whose outputs are spike trains, the population rate, and the electrically evoked compound action potential (ECAP). The unknown parameters were calibrated only on cat single-fiber statistics, with all six calibration targets matched within 4\%. Without refitting, the model reproduces a single-fiber dynamic range of about 1~dB versus 9.9~dB for the population, the loss of phase locking at high pulse rates, and subthreshold masking, and it agrees with human ECAP pulse-train data: adaptation-index errors are at most 0.09 and the maximum alternation depths are 0.21/0.22/0.29 versus 0.19/0.22/0.24 in humans. Ablation shows that ECAP alternation arises mainly from fiber-to-fiber threshold heterogeneity, contrary to the common attribution to refractoriness, and a validity map shows that neither homogeneous nor static models can replace the heterogeneous model at the clinical rates of 900--3500\pps. Under identical protocols and data, the model outperforms three published models (S-BLIF, the van Gendt model, and the Bruce model) by 5:4, 7:2, and 7:3 on items that neither model was calibrated on, and it gives the smallest errors on human ECAP adaptation and alternation depth. Finally, we derive a deterministic, differentiable per-pulse reduced model (median held-out error 7.2\%, about 1/400 of the computational cost) and use it to close the loop from virtual patients through ECAP-based identification to personalized encoder training. Scored on the mechanistic model, the personalized encoder lowers the error with respect to a normal-hearing target from 0.70 for continuous interleaved sampling (CIS) to 0.22.
\end{abstract}


\section{Introduction}
\IEEEPARstart{T}{he} cochlear implant is the most successful neural prosthesis to date. It splits sound into frequency bands and uses the envelope of each band to modulate a pulse train on the corresponding electrode, bypassing damaged hair cells and exciting spiral-ganglion neurons directly. Each pulse is typically a biphasic rectangular pulse with phases of about 25\us; the two phases carry equal and opposite charge so that no net charge accumulates at the electrode--tissue interface. Clinical pulse rates lie between about 900 and 3500 pulses per second (pps). Because information reaches the brain only as auditory-nerve spikes, whether a coding strategy is good ultimately depends on how its pulse trains are represented in the nerve.

The nerve does not respond to each pulse independently. After a spike, a fiber enters an absolute refractory period of about 0.3\ms\ followed by relative refractoriness~\cite{miller2001}. A subthreshold pulse first lowers (facilitation) and then raises (accommodation) the threshold for subsequent pulses~\cite{cartee2000}. Under sustained stimulation the spike rate declines over tens to hundreds of milliseconds~\cite{zhang2007}, and even subthreshold high-rate trains can reduce later responses~\cite{miller2011}. These effects are superimposed on intrinsic stochasticity, and because the fibers under one electrode differ in threshold, noise, and refractoriness, the population exhibits patterns that no single fiber shows. The population output accessible in the clinic is the ECAP, the summed potential of many synchronously firing fibers recorded on a neighboring electrode. In human CI users, ECAPs to 900--2400\pps\ trains show pronounced alternation between odd and even pulses and stronger adaptation at higher rates~\cite{hughes2017}; these patterns are the population-level signature of the mechanisms above.

Most existing models start from a single fiber. The stochastic-threshold model of Bruce \emph{et al.}~\cite{bruce1999a,bruce1999b} and the point-process model of Goldwyn \emph{et al.}~\cite{goldwyn2012} describe threshold stochasticity and refractoriness in compact phenomenological form. Van Gendt \emph{et al.} added adaptation and accommodation and simulated population ECAPs with a three-dimensional field model~\cite{vangendt2016,vangendt2019,denobel2024}. Joshi \emph{et al.} used an EIF model with two spike-initiation sites~\cite{joshi2017}, Kipping and Nogueira extended a single-fiber model to a population with fiber-to-fiber variability~\cite{kipping2022}, and the S-BLIF model of Takanen and Seeber covers refractoriness, facilitation, accommodation, and adaptation at the single-fiber level~\cite{takanen2022}. Two gaps remain. First, single-fiber models are mostly validated on animal single-fiber data and rarely tested, with one parameter set, against human ECAP pulse-train patterns. Second, they are all stochastic simulators that provide no gradients and therefore cannot be embedded directly in optimization-based encoder design.

This work addresses three questions:
\begin{enumerate}
\item How do stimulus history (refractoriness, facilitation and accommodation, adaptation) and fiber-to-fiber heterogeneity each shape the dynamic response of a local fiber population to pulse trains?
\item Under which conditions can simpler homogeneous or static models replace the full model?
\item Can a fast, differentiable forward model be derived from the mechanistic model for encoder optimization and personalization?
\end{enumerate}
The modeling serves both prediction (the population response to new stimuli) and control (designing the stimulus so that the neural response approaches that of normal hearing). Our contributions are: a stochastic EIF population model calibrated on cat single-fiber data that reproduces human ECAP pulse-train patterns without refitting; an ablation and validity analysis identifying threshold heterogeneity as the main source of ECAP alternation and showing that the heterogeneous dynamic model cannot be simplified at clinical rates; a same-protocol comparison with three published models; and a differentiable reduced model that enables ECAP-based patient identification and gradient-based personalized encoding.

\section{Problem Formulation}
\subsection{System Boundary, Inputs, and Outputs}
The modeled system is the local population of auditory-nerve fibers under a single CI electrode; we study how it is stochastically excited, becomes refractory, recovers, adapts, and sums into a population response when driven by biphasic pulse trains. Table~\ref{tab:system} lists its elements. The input is the current that the implant controls exactly, and the ECAP output is measurable in the clinic, so the model can be used both to predict responses to a given stimulus and to infer patient parameters from measurements.

\begin{table}[!t]
\caption{System Boundary, Inputs, States, and Outputs}
\label{tab:system}
\centering\footnotesize
\begin{tabular}{@{}>{\raggedright}p{0.24\columnwidth}>{\raggedright\arraybackslash}p{0.68\columnwidth}@{}}
\toprule
Element & Content\\
\midrule
Entities & $N$ uncoupled auditory-nerve fibers with different parameters\\
Input $u(t)$ & Single-electrode current $I(t)$: charge-balanced biphasic pulses with arbitrary phase width, interphase gap, amplitude, and timing\\
State $x(t)$ & Per fiber: membrane potential $V$; facilitation $F$, accommodation $C$, and adaptation $A_1$, $A_2$ of the dynamic threshold; time since the last spike\\
Output $y(t)$ & Spike times of each fiber; population rate $r(t)$; per-pulse ECAP amplitude\\
Outside the boundary & Intracochlear field distribution (absorbed into coupling gains $g_i$), axonal conduction (absorbed into delays $d_i$), hair cells and central processing, coupling between fibers\\
\bottomrule
\end{tabular}
\end{table}

\subsection{Data}
Single-fiber recordings are only available from animals; human data are limited to population measures such as the ECAP. We therefore split the data into calibration data, used to fix unknown parameters, and validation data, which play no role in calibration and are used only for testing (Table~\ref{tab:data}). Keeping the two strictly separate avoids validating on what was fitted.

\begin{table}[!t]
\caption{Data Sources and Their Use}
\label{tab:data}
\centering\footnotesize
\setlength{\tabcolsep}{3pt}
\begin{tabular}{@{}>{\raggedright}p{0.27\columnwidth}>{\raggedright}p{0.12\columnwidth}>{\raggedright}p{0.37\columnwidth}>{\raggedright\arraybackslash}p{0.16\columnwidth}@{}}
\toprule
Source & Species & Content & Use\\
\midrule
Miller 1999~\cite{miller1999} & Cat & Threshold, RS, latency, jitter (monophasic pulses) & Calibration\\
Miller 2001~\cite{miller2001} & Cat & Refractory recovery (masker--probe) & Calibration\\
Bruce 1999~\cite{bruce1999a}, van Gendt 2020~\cite{vangendt2020} & Cat & Refractory-parameter distribution; adaptation time constants 23 and 212\ms & Fixed\\
Zhang 2007~\cite{zhang2007}, Miller 2008~\cite{miller2008} & Cat & Rate adaptation, ISI, phase locking, sustained rate & Validation\\
Javel 1990~\cite{javel1990}, Miller 2011~\cite{miller2011}, Cartee 2000~\cite{cartee2000} & Cat & Rate effect on growth, subthreshold masking, biphasic facilitation & Validation\\
Heffer 2010~\cite{heffer2010} & Guinea pig & Onset threshold vs.\ pulse rate & Validation\\
Hughes 2017~\cite{hughes2017} & Human & 13-pulse ECAP: alternation, adaptation, stochastic state, recovery & Validation\\
\bottomrule
\end{tabular}
\end{table}

\subsection{Parameters and Evaluation Metrics}
Before modeling, the parameters were classified as known, unknown, or assumed. Known parameters are taken from the literature: the membrane time constant $\tau_m = 248\us$, the across-fiber distribution of refractory parameters~\cite{bruce1999a}, the coefficient of variation of the relative spread across fibers~\cite{miller1999}, and the two adaptation time constants~\cite{vangendt2020}. Unknown parameters are calibrated on single-fiber statistics: the electrode--fiber coupling $g$, membrane noise $\sigma_0$, spike-initiation slope $\Delta_T$, conduction delay $d$, local refractory parameters, and the amplitudes and time constants of facilitation, accommodation, and adaptation. Assumed parameters have no direct data, e.g., the population size $N$, the ECAP unit-response shape, the local threshold spread (4~dB), and conduction jitter; for these we performed convergence and sensitivity analyses.

The model is compared with experiments at three levels. At the single-fiber level we use the firing-efficiency curve, threshold, relative spread (RS, the ratio of threshold standard deviation to mean), latency and jitter, refractory recovery, vector strength (VS, a measure of phase locking to the pulses), and sustained rate. At the population level we use the dynamic range of the growth function (the current range in dB over which the firing fraction rises from 10\% to 90\%). For human ECAPs we follow Hughes and Laurello~\cite{hughes2017}: the adaptation index is the mean ECAP of pulses 2--13 divided by the first-pulse ECAP; the alternation depth is the mean magnitude of the difference between adjacent odd and even pulses; further metrics are the pulse rate of maximum alternation, the rate at which alternation disappears (the ``stochastic'' rate), and the ECAP recovery time constant in a masker--probe paradigm. Errors of the reduced model and of the encoders are measured by the normalized root-mean-square error (NRMSE).

\subsection{Problem Analysis}
\begin{figure}[!t]
\centering
\includegraphics[width=\columnwidth]{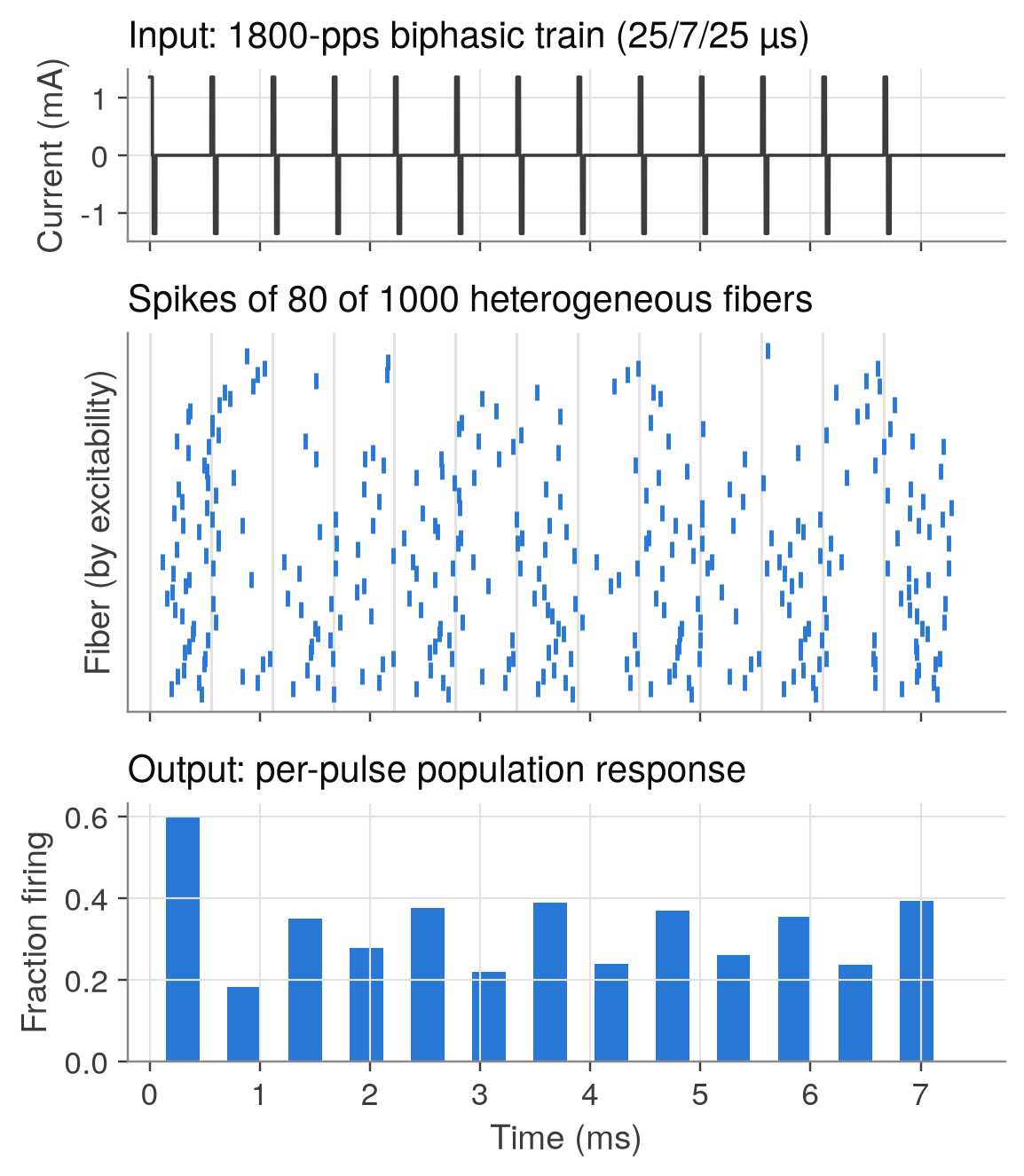}
\caption{Task scenario. A 1800-pps biphasic pulse train (top) drives a heterogeneous fiber population; the spikes of individual fibers (middle) sum into the per-pulse population response (bottom). Fibers are sorted from most to least excitable.}
\label{fig:scenario}
\end{figure}

Fig.~\ref{fig:scenario} illustrates the task with one simulation: thirteen biphasic pulses at 1800\pps\ act on 1000 fibers with different parameters. The first pulse fires about 60\% of the fibers; because these are still refractory, the following pulses can only excite the remaining fibers, so the per-pulse population response alternates and settles after several pulses.

This example exposes the features a model must capture. First, the system is strongly nonlinear: a single fiber fires all-or-none with a dynamic range of only about 1~dB and saturates, so no transfer function exists and time-domain state equations are required. Second, it has memory: the response to each pulse depends on stimulation and spiking over the preceding milliseconds to hundreds of milliseconds, spanning three time scales---sub-millisecond refractoriness, millisecond facilitation and accommodation, and adaptation over tens to hundreds of milliseconds---which a static pulse-by-pulse input--output map cannot describe. Third, it is stochastic: whether and when a fiber fires varies markedly across repetitions (RS $\approx 0.06$, jitter $\approx 100\us$), so an explicit noise term is needed. Fourth, the fibers differ substantially: the threshold standard deviation is about 4~dB and refractory parameters vary several-fold, and these differences largely determine the shape of the population response. Fifth, most internal parameters cannot be measured directly and differ across individuals, so they must be estimated from measurable inputs and outputs.

These features dictate the form of the model: noisy nonlinear state equations for each fiber, with separate dynamic-threshold states for the three time scales; a population of many fibers whose parameters are drawn from measured distributions; and a split of parameters into known, unknown, and assumed classes, with unknown parameters calibrated on single-fiber statistics and patient-specific parameters identified from ECAP measurements.

\section{Models}
\subsection{Model Hierarchy}
\begin{figure*}[!t]
\centering
\includegraphics[width=0.78\textwidth]{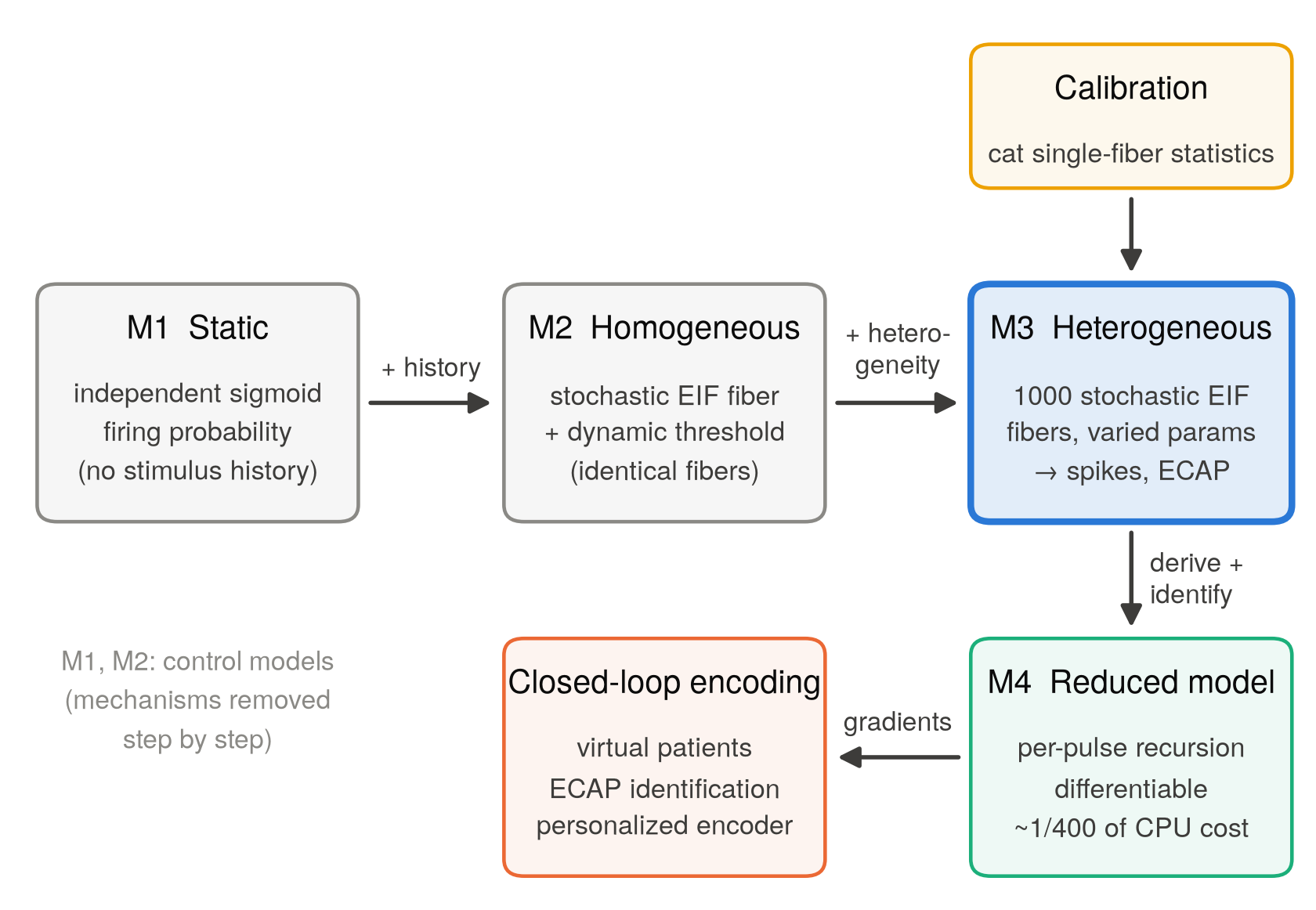}
\caption{Model hierarchy and data flow. M3 is the core model; its unknown parameters are calibrated on cat single-fiber statistics. M4 is derived from and identified on M3 and is used for closed-loop encoding.}
\label{fig:hierarchy}
\end{figure*}

We built a family of models of increasing complexity (Fig.~\ref{fig:hierarchy}). The static model M1 assumes that each pulse independently evokes a spike with a sigmoidal probability and contains no stimulus history. The homogeneous dynamic model M2 adds the full dynamic threshold to each fiber, but all fibers share the same parameters. The heterogeneous dynamic model M3 draws fiber parameters from literature distributions; it is the core model, and all validation, comparison, and application results refer to it. M1 and M2 are control models used to test, step by step, whether stimulus history and fiber heterogeneity can be omitted. The differentiable reduced model M4 is a deterministic per-pulse model derived from and identified on M3; it serves encoder training and patient identification, while final evaluation always returns to M3.

M3 is a gray-box model: the leaky membrane, sodium-driven spike initiation, and threshold dynamics fix its structure by mechanistic reasoning, while unknown parameters are estimated from data. M4 is a simplified model obtained by testing M3: its component functions are ``measured'' on the mechanistic model.

\subsection{Single Fiber: Stochastic EIF With a Dynamic Threshold}
In normalized units (resting potential 0, resting threshold 1), the membrane potential of fiber $i$ follows a stochastic exponential integrate-and-fire equation
\begin{equation}
\tau_m \frac{dV_i}{dt} = -V_i + \Delta_T\, e^{(V_i-\theta_i(t))/\Delta_T} + \tau_m g_i I(t) + \sigma_i(t)\sqrt{2\tau_m}\,\xi_i(t).
\label{eq:eif}
\end{equation}
The linear part corresponds to the RC equivalent circuit of the membrane and determines the strength--duration relation and the charge cancellation between the two phases of a biphasic pulse. The exponential term is a simplified sodium current with slope $\Delta_T$, $g_i$ is the electrode--fiber coupling, and $\xi_i$ is unit Gaussian white noise. Because of the exponential term, a membrane that crosses threshold does not fire immediately but accelerates at a rate that depends on how far it exceeds threshold. Latency and jitter therefore decrease with stimulus level, and the second phase of a biphasic pulse can pull the potential back and cancel a spike before initiation is complete. Both effects emerge from the mechanism without extra empirical functions.

The dynamic threshold combines refractory recovery and four state variables,
\begin{equation}
\theta_i(t) = R_i(t-t_s) + C_i - F_i + A_{1,i} + A_{2,i},
\label{eq:theta}
\end{equation}
\begin{equation}
R(s) = \frac{1}{1-e^{-(s-t_{\mathrm{abs}})/\tau_r}},
\end{equation}
where $t_s$ is the time of the last spike and $R$ follows the refractory-recovery form fitted by Miller \emph{et al.}~\cite{miller2001}. Facilitation $F$ and accommodation $C$ are both driven by membrane depolarization, the former fast and the latter slow; their difference makes a subthreshold conditioning pulse first lower and then raise the subsequent threshold. Adaptation has two components with $\tau_{A1} = 23\ms$ and $\tau_{A2} = 212\ms$~\cite{vangendt2020}:
\begin{align}
\tau_F\dot F &= k_F[V-v_{\mathrm{rest}}]_+ - F,\qquad \tau_C\dot C = k_C[V-v_{\mathrm{rest}}]_+ - C,\\
\dot A_1 &= -\frac{A_1}{\tau_{A1}},\qquad \tau_{A2}\dot A_2 = k_{\mathrm{sub}}[V-v_{\mathrm{rest}}-v_{\mathrm{sub}}]_+ - A_2.
\end{align}
Besides jumping at each spike, the slow component $A_2$ is slowly driven by subthreshold depolarization, which describes the masking of later responses by subthreshold pulse trains~\cite{miller2011}. Within the refractory period the membrane noise increases as $\sigma_i(t) = \sigma_{i0}R^{\kappa}$, matching the larger relative spread observed during refractoriness~\cite{miller2001}. A spike is registered when $V$ exceeds $\theta + 10\Delta_T$; then $V$ is reset and held at the reset value for $t_{\mathrm{abs}}$, $A_1$ and $A_2$ increase by $b_1$ and $b_2$, and $F$ is cleared. The combination of continuous dynamics and discrete jumps makes the single-fiber model a stochastic hybrid system.

\subsection{Population and Outputs}
The population consists of $N = 1000$ fibers obeying the equations above, with parameters $(g_i, \sigma_{i0}, t_{\mathrm{abs},i}, \tau_{r,i}, d_i)$ drawn independently from literature distributions: a threshold standard deviation of 4~dB, an RS coefficient of variation of 0.7~\cite{miller1999}, refractory parameters uniformly distributed over the ranges given by Bruce \emph{et al.}~\cite{bruce1999a}, and a conduction-delay standard deviation of 0.12\ms. Fibers are uncoupled, and the population output is the sum of fiber outputs. The recorded spike time is the local initiation time plus the conduction delay $d_i$ and conduction jitter. The population rate is
\begin{equation}
r(t) = \frac{1}{N}\sum_{i=1}^{N}\frac{n_i(t,\,t+\Delta t)}{\Delta t},
\end{equation}
and the ECAP is the superposition of a biphasic unit response $U$ for every spike, $\mathrm{ECAP}(t)=\sum_i\sum_k U(t-t_{ik}-d_E)$; the per-pulse ECAP amplitude is the N1--P2 peak-to-peak value. Because all comparisons are normalized to the first pulse or to the unmasked condition, the shape of $U$ only affects absolute amplitudes.

\subsection{Differentiable Reduced Model}
M3 is stochastic: every run produces different spikes, and the expected response requires averaging over many fibers and repetitions. Moreover, ``fire or not'' is a step function of the input, so the gradient of a single simulation with respect to pulse amplitude is zero almost everywhere or undefined. M3 thus cannot be used directly for gradient-based encoder training. M4 instead propagates the probability distribution of the population state, with the pulse index $k$ as discrete time. For each quadrature node $i$ of the heterogeneity distribution, the state is the probability $q_{i,k}(a)$ that the last spike occurred $a$ pulses earlier (the ``age'' of the fiber) together with the adaptation state $A_{i,k}$. The firing probability of a fiber of age $a$ at pulse $k$ is
\begin{equation}
p_{i,k}(a) = \Phi\!\left(\frac{x_{i,k} - T_{i,k}(a)}{\mathrm{RS}_i\,\rho(\Delta t_a)\,T_{i,k}(a)}\right),
\end{equation}
\begin{equation}
T_{i,k}(a) = \tilde R(\Delta t_a) + A_{i,k} + \textstyle\sum_{j} h(\Delta t_j, x_{i,j}),
\end{equation}
where $x_{i,k}$ is the pulse amplitude normalized by the fiber threshold, $\tilde R$ is the refractory-recovery function, $\rho$ is the amplification of the relative spread during refractoriness, and $h$ is the facilitation--accommodation kernel left by subthreshold pulses. The expected firing fraction and the state update are
\begin{gather}
y_{i,k} = \textstyle\sum_a q_{i,k}(a)\,p_{i,k}(a),\qquad q_{i,k+1}(0) = y_{i,k},\\
q_{i,k+1}(a+1) = q_{i,k}(a)\,[1-p_{i,k}(a)],
\end{gather}
and the adaptation state increases with the expected spike count and decays exponentially. The output of M4 is deterministic, a single evaluation gives the expected response, and it is differentiable with respect to both pulse amplitudes and model parameters, so gradients can be back-propagated directly. The component functions $\tilde R$, $\rho$, $h$, the relative spread, and the latency are all measured on M3 in the same way an experimenter measures a real fiber, without using any experimental data. Because the components are assumed to combine additively, five global gains (subthreshold-kernel gain, adaptation gain, refractory shift, RS gain, and subthreshold-adaptation coefficient) are added and identified on the population responses of M3 to absorb interaction errors.

\section{Numerical Solution and Parameter Estimation}
\subsection{Numerical Integration}
The membrane equation~\eqref{eq:eif} is a stochastic differential equation, discretized with the Euler--Maruyama scheme at step $h = 1\us$:
\begin{multline}
V_{n+1} = V_n + \frac{h}{\tau_m}\left[-V_n + \Delta_T e^{(V_n-\theta_n)/\Delta_T}\right]\\
+ g I_n h + \sigma_n\sqrt{2h/\tau_m}\,\xi_n .
\end{multline}
The scheme has strong order 0.5 and weak order 1. With white noise, higher-order deterministic schemes do not improve accuracy, and the spike criterion must be checked at every step anyway, so Runge--Kutta methods are not used. The slow variables $F$, $C$, $A_1$, and $A_2$ obey linear relaxation equations; holding the drive constant within a step, they are advanced exactly by exponential integration, $x_{n+1} = x_n e^{-h/\tau} + (1-e^{-h/\tau})\,x_\infty(V_n)$, which removes truncation error in the linear part and avoids stiffness. The argument of the exponential term is capped at 12 to prevent overflow, and pulse onsets and offsets are converted to integer step indices so that phase widths and interphase gaps fall exactly on the time grid.

\subsection{Single-Fiber Calibration}
Calibration proceeds in stages; the objective is the sum of squared relative errors between model and experimental statistics, minimized by Nelder--Mead. Stage~1 fits $\sigma_0$ and $\Delta_T$ to the RS and the jitter at threshold for 39-\si{\micro\second} monophasic pulses; $g$ then follows analytically from the inverse proportionality between threshold and $g$, and the conduction delay $d$ follows from the latency difference. Stage~2 fits the local refractory parameters under the same masker--probe protocol as Miller \emph{et al.}, so that the protocol-derived absolute refractory period and recovery time constant equal 0.33 and 0.41\ms. In Stage~3 the facilitation, accommodation, and adaptation parameters are set by hand to reproduce qualitative phenomena, after which Stages~1--2 are repeated to remove interactions. Table~\ref{tab:calib} lists the results.

\begin{table}[!t]
\caption{Single-Fiber Calibration (Cat, 39-\si{\micro\second} Monophasic Cathodic Pulses~\cite{miller1999,miller2001})}
\label{tab:calib}
\centering\footnotesize
\begin{tabular}{@{}lcc@{}}
\toprule
Statistic & Experiment & Model\\
\midrule
Threshold & 543\,\si{\micro\ampere} & 542\,\si{\micro\ampere}\\
Relative spread (RS) & 0.063 & 0.064\\
Latency at threshold & 647\us & 650\us\\
Jitter at threshold & 107\us & 110\us\\
Absolute refractory period (protocol) & 0.33\ms & 0.319\ms\\
Refractory recovery time constant & 0.41\ms & 0.405\ms\\
\bottomrule
\end{tabular}
\end{table}

The final parameters are $\Delta_T = 0.319$, $\sigma_0 = 0.0665$, $d = 0.396\ms$, local $t_{\mathrm{abs}} = 0.306\ms$, local $\tau_r = 0.707\ms$, $\kappa = 1$, $k_F = 0.5$, $\tau_F = 0.3\ms$, $k_C = 0.3$, $\tau_C = 1.5\ms$, $b_1 = b_2 = 0.005$, $k_{\mathrm{sub}} = 0.3$, and $v_{\mathrm{sub}} = 0.2$. The local $\tau_r$ exceeds the protocol-derived recovery time constant because the probe threshold measured by the protocol is also affected by noise amplification and facilitation.

\subsection{Derivation and Identification of the Reduced Model}
The component functions of M4 were measured on single fibers of M3 in about 23~s. The five global gains were identified on the per-pulse population responses of M3 with the normalized mean-square error as loss, using 200 Adam steps; gradients come from automatic differentiation and were checked against finite differences. Identification used 27 stimuli (constant-amplitude trains at seven rates and three levels, and six amplitude-modulated trains); 15 further stimuli never used in identification form the test set, covering unseen rates and levels, amplitude modulation, irregular timing, and the 13-pulse paradigm of Hughes and Laurello. The identified subthreshold-kernel gain is 0.29, indicating that direct superposition overestimates facilitation and accommodation.

\subsection{Implementation}
All code is written in Python. The stochastic simulator is compiled with numba and runs in parallel on 128 CPU cores; the reduced model and the encoders are implemented in PyTorch for automatic differentiation (Table~\ref{tab:code}). A population simulation of 1000 fibers $\times$ 10 repetitions of a 60-ms stimulus takes about 0.6~s on 128 cores. All experiments are run by scripts E01--E08, whose results are stored as JSON files from which every figure in this paper is generated.

\begin{table}[!t]
\caption{Program Structure}
\label{tab:code}
\centering\footnotesize
\begin{tabular}{@{}>{\raggedright}p{0.33\columnwidth}r>{\raggedright\arraybackslash}p{0.47\columnwidth}@{}}
\toprule
File & Lines & Function\\
\midrule
\texttt{sde.py} & 191 & Euler--Maruyama integration of the stochastic EIF fiber with dynamic threshold (numba, parallel)\\
\texttt{population.py} & 82 & Population simulation, rate, per-pulse response, ECAP; static model M1\\
\texttt{params.py} & 102 & Calibrated parameters, population sampling, Sobol quadrature nodes\\
\texttt{protocols.py} & 94 & Threshold and masker--probe protocols\\
\texttt{reduced.py} & 204 & Differentiable reduced model M4\\
\texttt{encoder.py} & 158 & Encoders, virtual patients, normal-hearing target\\
\texttt{sblif.py}, \texttt{pulsemodels.py} & 401 & Baselines S-BLIF*, vG*, Bruce*\\
\texttt{experiments/e01}--\texttt{e08} & 1634 & Calibration, validation, validity map, reduction, application, convergence, comparison\\
\bottomrule
\end{tabular}
\end{table}

\section{Results}
\subsection{Single-Fiber Level}
\begin{figure*}[!t]
\centering
\includegraphics[width=0.86\textwidth]{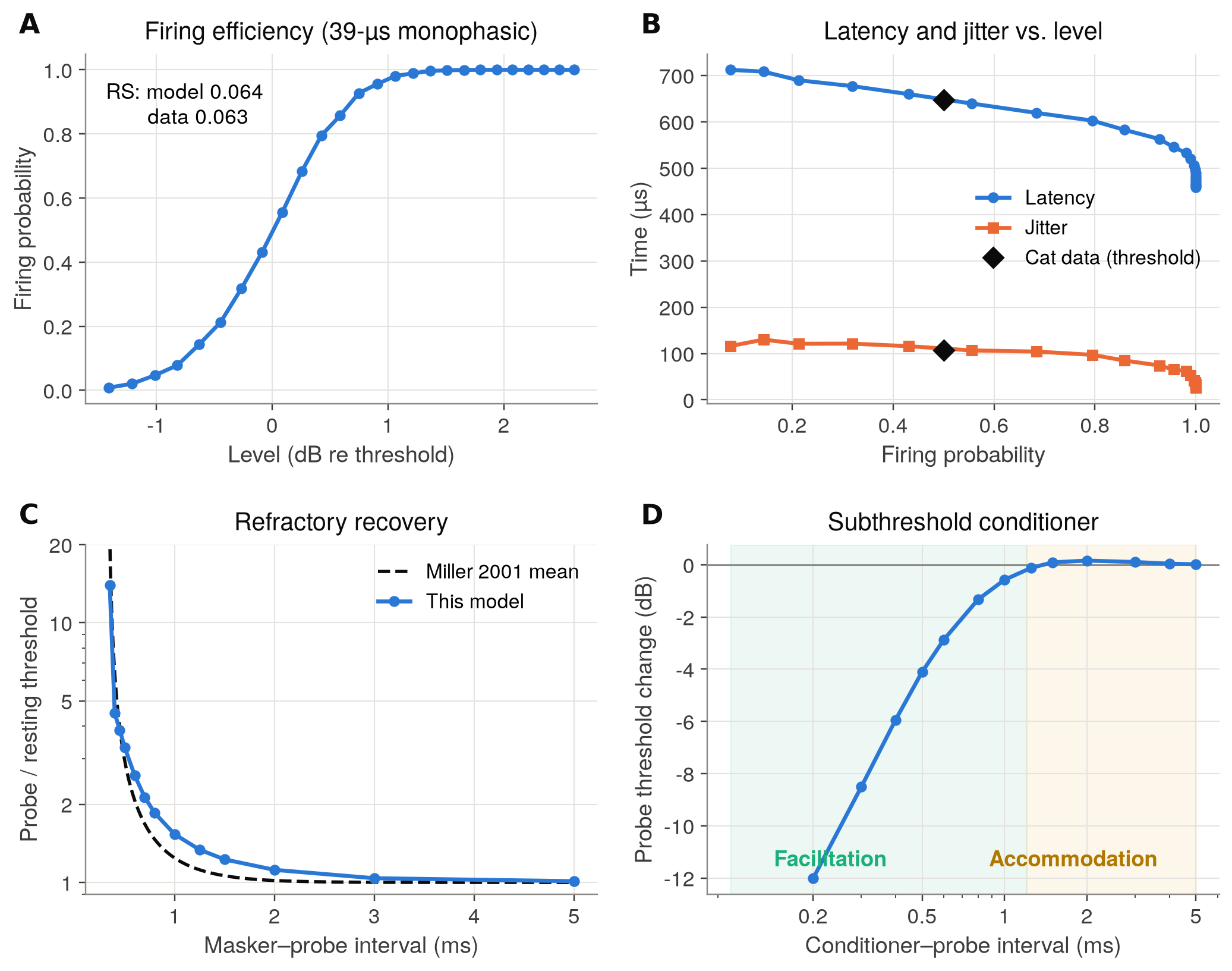}
\caption{Single-fiber responses to single pulses. (A) Firing-efficiency curve. (B) Latency and jitter versus firing probability; black diamonds are cat data at threshold. (C) Refractory recovery; the dashed line is the mean curve of Miller 2001. (D) Effect of a subthreshold conditioning pulse on probe threshold.}
\label{fig:single}
\end{figure*}

Fig.~\ref{fig:single} summarizes single-pulse properties. The firing-efficiency curve is sigmoidal with RS 0.064, matching the experimental 0.063 (Fig.~\ref{fig:single}A). Latency and jitter decrease monotonically with level, latency falling from about 720\us\ near threshold to about 460\us\ at saturation (Fig.~\ref{fig:single}B); only the value at threshold was calibrated, and the level dependence follows from the EIF initiation mechanism. The chronaxie of the strength--duration curve is about 343\us, within the 200--400\us\ range typical of cat fibers; for 26-\si{\micro\second} pulses, which were not used for calibration, the threshold is 3.4~dB above that for 39\us\ and the latency is 637\us\ (data 606\us). Refractory recovery agrees with the mean curve of Miller 2001 (Fig.~\ref{fig:single}C), and at a masker--probe interval of 0.35\ms\ the relative spread grows to about 0.38, reproducing the increased stochasticity during refractoriness~\cite{miller2001}. A subthreshold conditioning pulse lowers the probe threshold by up to about 12~dB within 1\ms\ and slightly raises it afterwards (Fig.~\ref{fig:single}D), i.e., facilitation followed by accommodation.

\begin{figure*}[!t]
\centering
\includegraphics[width=0.86\textwidth]{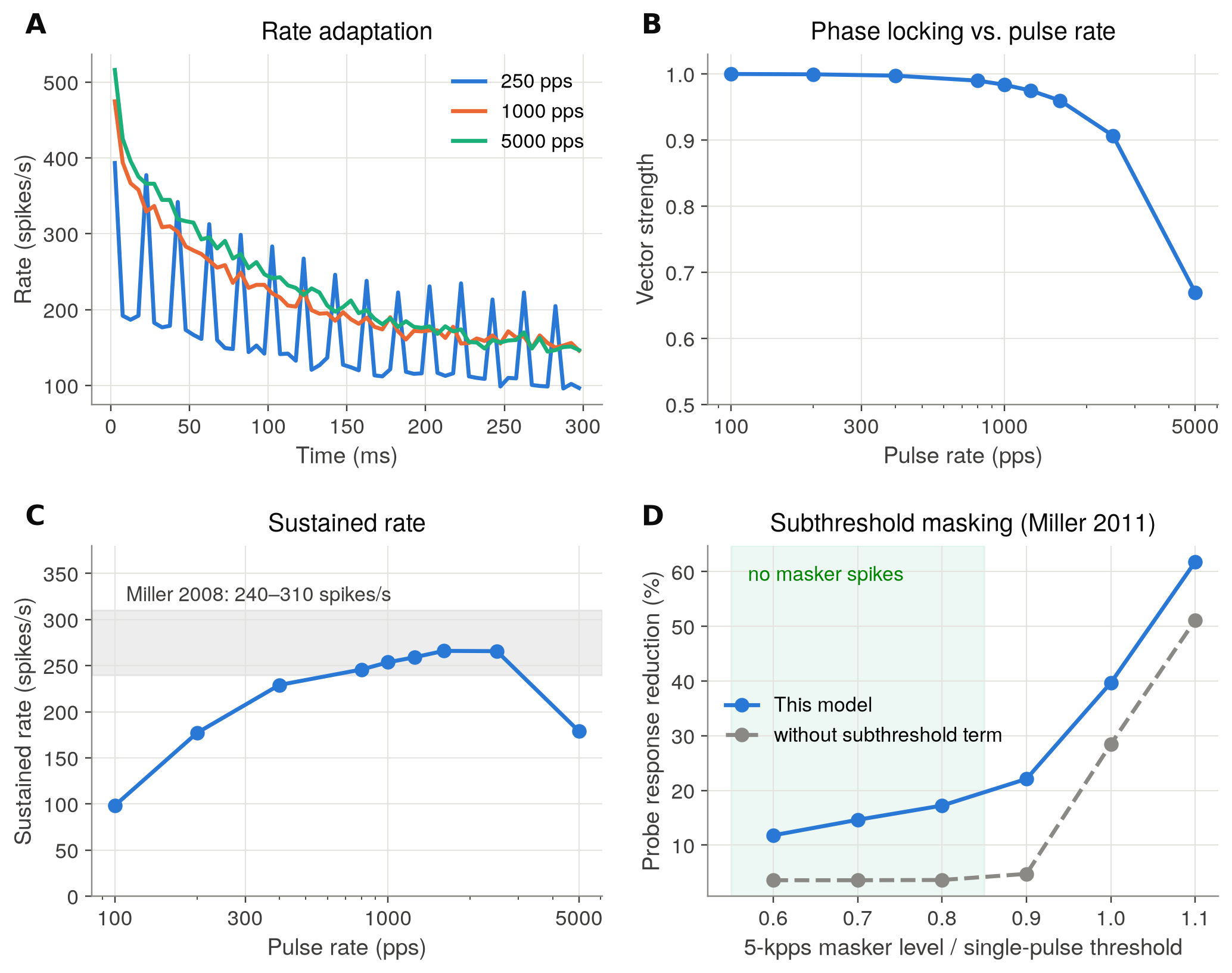}
\caption{Single-fiber responses to pulse trains. (A) Rate adaptation at different pulse rates. (B) Loss of phase locking with pulse rate. (C) Sustained rate; the gray band is the range of Miller 2008. (D) Reduction of the probe response by a 5000-pps masker in the paradigm of Miller 2011; within the green region the masker itself evokes almost no spikes.}
\label{fig:trains}
\end{figure*}

Pulse-train properties are shown in Fig.~\ref{fig:trains}. The spike rate halves over 300\ms, and at 250\pps\ the PSTH peaks at every pulse (Fig.~\ref{fig:trains}A), consistent with the two-time-constant adaptation reported by Zhang \emph{et al.}~\cite{zhang2007}. Vector strength exceeds 0.99 up to 800\pps\ and then declines, to 0.91 at 2500\pps\ and 0.67 at 5000\pps\ (Fig.~\ref{fig:trains}B), in line with strong phase locking at low rates and its loss at high rates~\cite{miller2008}. The sustained rate is 246--266 spikes/s between 800 and 2500\pps, within the 240--310 spikes/s range of Miller 2008 (Fig.~\ref{fig:trains}C). ISI distributions cluster at integer multiples of the pulse period at 250\pps\ and show multiple peaks at 2, 3, and 4\ms\ at 1000\pps, also as in Miller 2008.

Fig.~\ref{fig:trains}D corresponds to the subthreshold masking reported by Miller \emph{et al.} in 2011~\cite{miller2011}: a 5000-pps masker that by itself evokes almost no spikes reduces the response to a following probe train by 12--17\%; removing the subthreshold drive $k_{\mathrm{sub}}$ of the adaptation reduces the effect to about 4\%. Miller \emph{et al.} explained the phenomenon with a biophysical model containing low-threshold potassium channels; our model produces the same behavior with a threshold component slowly driven by subthreshold depolarization. The model also reproduces the observation of Javel~\cite{javel1990} that increasing the pulse rate from 100 to 800\pps\ markedly flattens the growth of firing efficiency with current, the 20--80\% range widening from 0.94 to 3.37~dB; in the guinea-pig paradigm of Heffer \emph{et al.}~\cite{heffer2010} the threshold over the first 2\ms\ decreases with pulse rate, by 1.6~dB at 5000\pps.

\subsection{Population and Human ECAP}
\begin{figure*}[!t]
\centering
\includegraphics[width=0.86\textwidth]{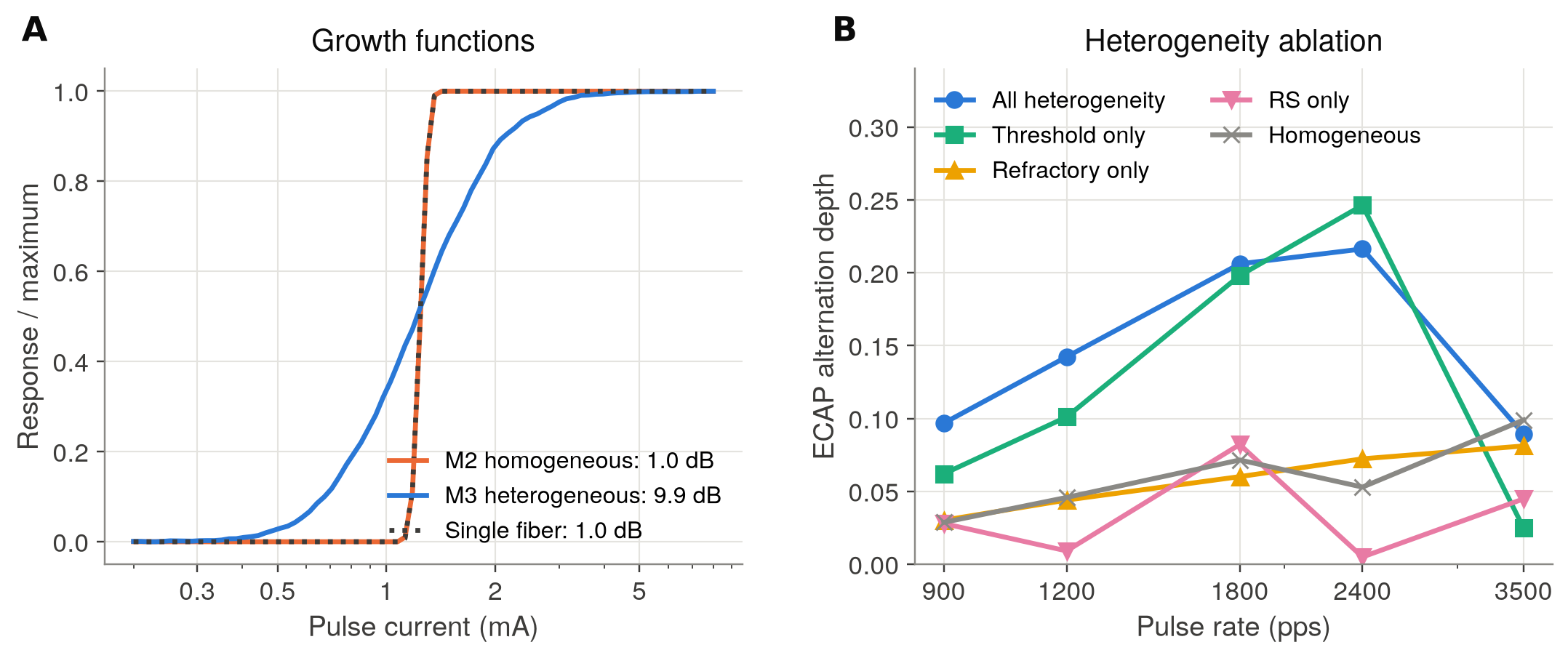}
\caption{Population properties. (A) Growth functions and dynamic ranges of a single fiber and of homogeneous and heterogeneous populations. (B) Heterogeneity ablation: ECAP alternation depth versus pulse rate when only one type of fiber-to-fiber difference is kept.}
\label{fig:population}
\end{figure*}

A single fiber has a very steep growth function with a dynamic range of about 1.0~dB; a homogeneous population merely averages identical curves and still spans 1.0~dB, whereas the heterogeneous population spans 9.9~dB (Fig.~\ref{fig:population}A), consistent with clinical ECAP growth functions that extend over tens of current units. The wide population dynamic range thus stems mainly from threshold differences among fibers rather than from single-fiber stochasticity.

\begin{figure*}[!t]
\centering
\includegraphics[width=0.86\textwidth]{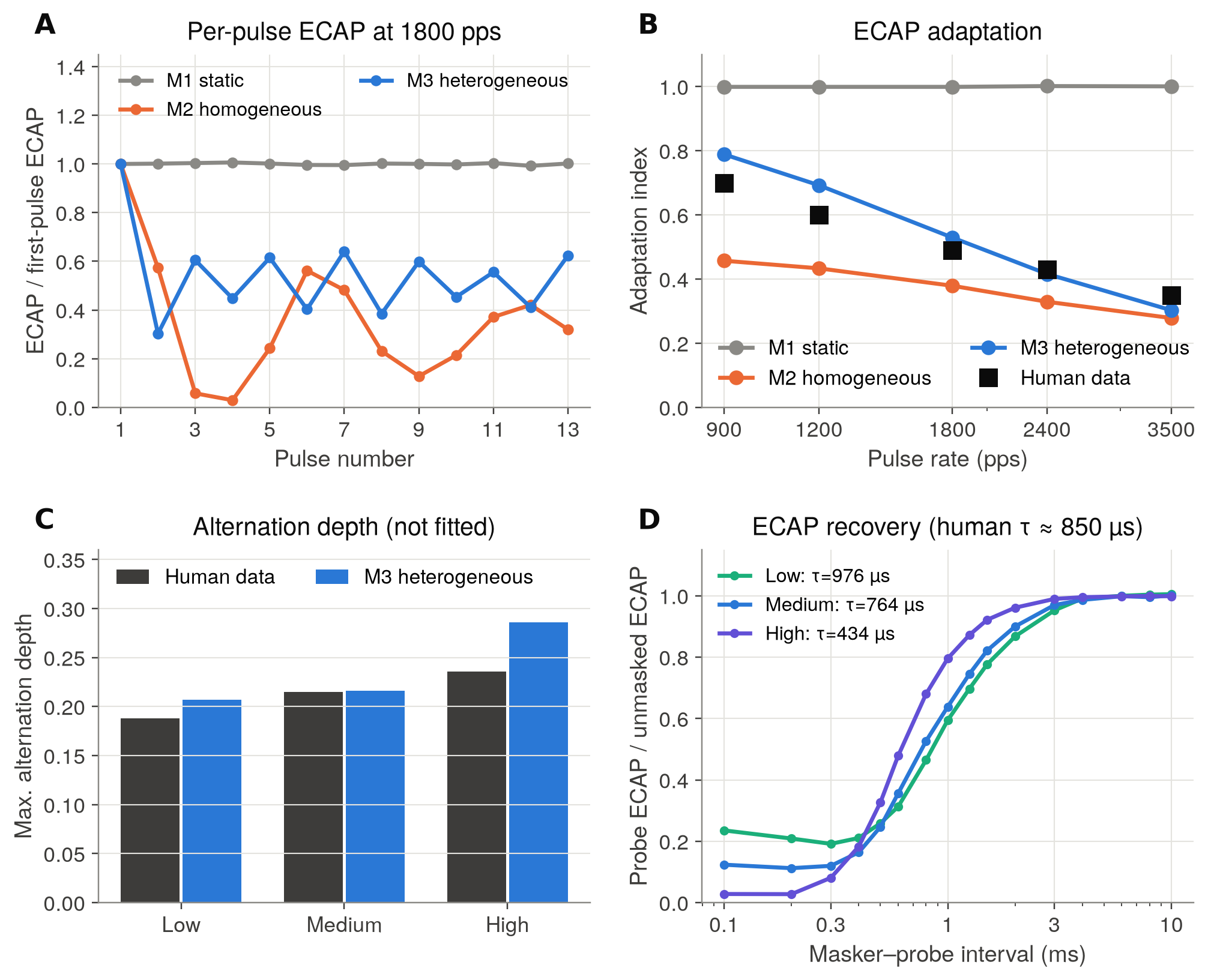}
\caption{Test against human ECAP pulse-train patterns (none used for calibration). (A) Per-pulse ECAP of the three models at 1800\pps, medium level. (B) Adaptation index versus pulse rate; black squares are the human data of Hughes and Laurello 2017. (C) Maximum alternation depth at three levels. (D) ECAP recovery in a masker--probe paradigm.}
\label{fig:ecap}
\end{figure*}

Fig.~\ref{fig:ecap} compares the population output with human ECAP data, none of which was used for calibration. The per-pulse ECAP of the static model equals the first-pulse ECAP and shows neither alternation nor adaptation; the homogeneous model alternates but with an unrealistic synchronous ``beating'' pattern; the heterogeneous model produces a steady alternation similar to human ECAPs (Fig.~\ref{fig:ecap}A). Its adaptation index at 900--3500\pps\ is 0.79, 0.69, 0.53, 0.42, and 0.30, versus 0.70, 0.60, 0.49, 0.43, and 0.35 in humans, with errors no larger than 0.09 and the same monotonic decrease with rate (Fig.~\ref{fig:ecap}B). At low, medium, and high levels the maximum alternation depth is 0.21, 0.22, and 0.29, versus 0.19, 0.22, and 0.24 in humans (Fig.~\ref{fig:ecap}C). At low and medium levels the alternation disappears at 3500\pps, where the population enters the stochastic state. The ECAP recovery time constant at the medium level is 764\us, close to the human value of about 850\us, and recovery speeds up with level (Fig.~\ref{fig:ecap}D).

The origin of ECAP alternation is revealed by ablation (Fig.~\ref{fig:population}B). Keeping only threshold differences yields alternation depths up to 0.25, comparable to the fully heterogeneous population; keeping only RS or refractory differences yields at most about 0.08, close to the homogeneous population; latency differences do not affect ECAP amplitude. The steady alternation in human ECAPs therefore arises mainly from threshold heterogeneity: the first pulse excites the more excitable fibers, which are still refractory at the next pulse, while the less excitable fibers not recruited by the first pulse cannot compensate, giving a high--low--high pattern; the continuous threshold distribution staggers recovery across fibers and smooths the synchronous beating of a homogeneous population into a gradually decaying alternation. Explaining ECAP alternation solely by refractory synchronization of a homogeneous population is therefore insufficient.

\subsection{Validity of Simplified Models}
To quantify when simpler models suffice, we computed the errors of M1 and M2 relative to M3 for 200-ms constant-amplitude trains on a grid of first-pulse response fractions 0.1--0.99 and pulse rates 250--5000\pps. A simplified model is deemed applicable only if all four tolerances are met: mean-rate error below 10\%, PSTH NRMSE below 25\%, VS difference below 0.1, and per-pulse pattern error below 25\%.

\begin{figure*}[!t]
\centering
\includegraphics[width=0.78\textwidth]{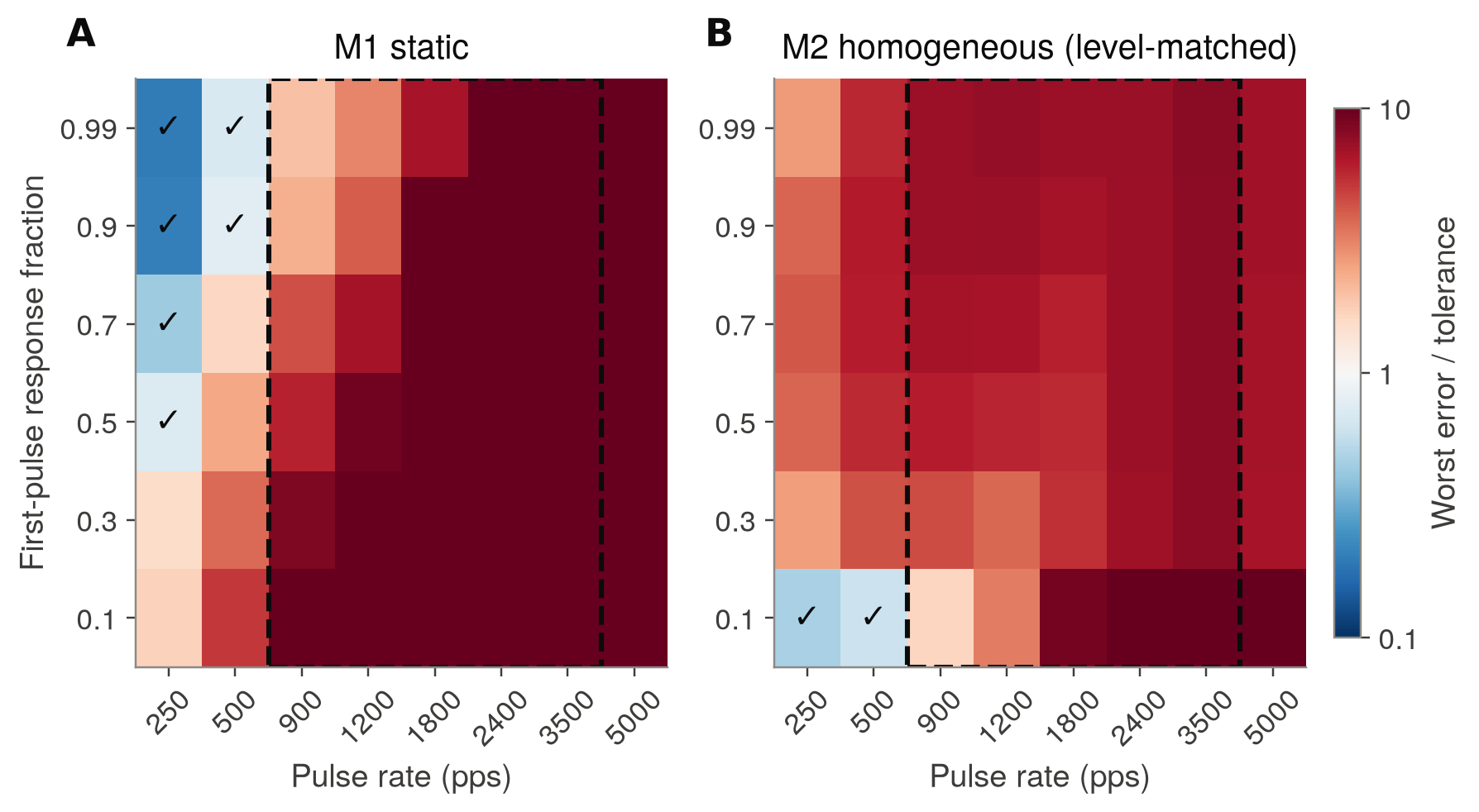}
\caption{Validity of the simplified models relative to the heterogeneous model. Color shows the largest error relative to its tolerance (log scale); \cmark\ marks grid points where all four tolerances are met; the dashed box marks the clinical range of 900--3500\pps.}
\label{fig:validity}
\end{figure*}

As Fig.~\ref{fig:validity} shows, the static model is applicable only at low rates---250\pps\ with a first-pulse fraction of at least 0.5 and 500\pps\ with a fraction of at least 0.9---covering 12.5\% of the grid; the level-matched homogeneous model is applicable only at a response fraction of 0.1 and rates up to 500\pps, covering 4.2\%. Within the clinical range of 900--3500\pps\ neither simplified model meets the tolerances at any grid point. The error of the static model grows sharply above 900\pps, showing that stimulus history cannot be omitted; the PSTH error of the homogeneous model exceeds the 0.25 tolerance almost everywhere in this range, mostly lying between 0.3 and 0.75, showing that fiber heterogeneity cannot be omitted either. This provides a quantitative justification for adopting the heterogeneous dynamic model as the core model.

\subsection{Comparison With Published Models}
To assess relative merit, M3 was compared item by item with three published models under the same experimental protocols and data. S-BLIF* re-implements the equations and parameter tables of Takanen and Seeber~\cite{takanen2022}; single-pulse core parameters not given in the paper were calibrated to the same Miller 1999 targets as our model. vG* is a line-by-line port of PHAST, the public implementation of the van Gendt model~\cite{vangendt2016,vangendt2019,denobel2024}, including stochastic threshold, refractoriness, spike-driven adaptation, and per-pulse accommodation, with parameters from the original papers. Bruce* is the stochastic-threshold-plus-refractoriness model of Bruce \emph{et al.}~\cite{bruce1999a,bruce1999b}, without adaptation or accommodation. In their original form vG* and Bruce* rely on an external model for the deterministic threshold of each pulse shape; here they share the single-pulse thresholds of our model, so the pulse-width dependence of threshold is not scored for them. All models run identical protocol code and are switched by an environment variable.

For every item we record which models were calibrated on the corresponding data. Items on which neither model of a pair was calibrated constitute a fair test and are called \emph{independent validation items}; all comparable items, including calibration targets, are called \emph{all comparable items}.

\begin{table*}[!t]
\caption{Item-by-Item Comparison of Four Models (\dag: Model Calibrated on This Item)}
\label{tab:compare}
\centering\scriptsize
\setlength{\tabcolsep}{3pt}\renewcommand{\arraystretch}{1.12}
\newcolumntype{C}[1]{>{\centering\arraybackslash}p{#1}}
\begin{tabular}{@{}>{\raggedright}p{0.235\textwidth}C{0.125\textwidth}C{0.13\textwidth}C{0.13\textwidth}C{0.13\textwidth}C{0.13\textwidth}@{}}
\toprule
Metric & Data & This model & S-BLIF* & vG* & Bruce*\\
\midrule
C1--C4 39-\si{\micro\second} threshold / RS / latency / jitter & 543\,\si{\micro\ampere} / 0.063 / 647 / 107\us & 542 / 0.064 / 650 / 110\calib & 544 / 0.062 / 641 / 103\calib & 543 / 0.063 / 647 / 105\calib & 543 / 0.063 / 647 / 105\calib\\
V1 threshold 26 vs.\ 39\us & 4.43~dB & 3.45 & 3.28 & --- & ---\\
V2 26-\si{\micro\second} latency & 606\us & 637 & 634 & 647 & 647\\
V3 26-\si{\micro\second} jitter & 71\us & 107 & 97 & 106 & 106\\
V4 refractory recovery (RMS error) & Miller 2001 & 1.59~dB\calib & 4.49~dB & 4.65~dB & 4.26~dB\\
V5 VS $\geq 0.9$ at 800\pps, falling with rate & qualitative & 0.99$\to$0.67 \cmark & 0.91$\to$0.02 \cmark & 0.86$\to$0.00 \xmark & 0.86$\to$0.01 \xmark\\
V6 sustained rate at 2500/5000\pps & 240--310 spikes/s & 266 / 179 & 507 / 365\calib & 188 / 147\calib & 585 / 639\\
V7 subthreshold masking & probe reduced & 17\% \cmark\calib & $-3$\% \xmark & 57\% \cmark & 1\% \xmark\\
V8 Heffer: onset threshold falls with rate & $<0$ & $-1.6$~dB \cmark & $-4.4$~dB \cmark & $-0.9$~dB \cmark & $-0.9$~dB \cmark\\
V9 Heffer: onset DR grows with rate & $>0$ & \xmark & \xmark & \xmark & \xmark\\
V10 Javel: growth flattens with rate & qualitative & \cmark & \cmark & \cmark & \cmark\\
V11 biphasic facilitation (Cartee 2000) & $<0$ & $-0.54$~dB \cmark & $-3.41$~dB \cmark\calib & $\approx 0$ \xmark & $\approx 0$ \xmark\\
P1 human ECAP adaptation index (RMSE) & 0.70 \ldots\ 0.35 & \textbf{0.064} & 0.109 & 0.080 & 0.069\\
P2 maximum alternation depth (RMSE) & 0.19 / 0.22 / 0.24 & \textbf{0.031} & 0.066 & 0.079 & 0.231\\
P3 rate of maximum alternation (octave error) & 1175--1350\pps & 0.79 & 0.83 & 0.18 & 0.31\\
P4 stochastic rate (octave error) & 1825--2858\pps & 0.72 & 0.63 & 1.06 & 1.06\\
P5 ECAP recovery $\tau$ ($|\log_2|$ ratio) & $\approx 850\us$ & 0.45 & 0.28 & 0.53 & 0.39\\
P5b ECAP suppressed at 0.3-ms interval & $<0.3$ & \cmark & \xmark & \cmark & \cmark\\
P6 population DR $\gg$ single-fiber DR & qualitative & 1.0$\to$9.9~dB \cmark & 1.5$\to$10.2~dB \cmark & 1.5$\to$10.0~dB \cmark & 1.5$\to$10.0~dB \cmark\\
\bottomrule
\end{tabular}
\end{table*}

\begin{figure*}[!t]
\centering
\includegraphics[width=0.86\textwidth]{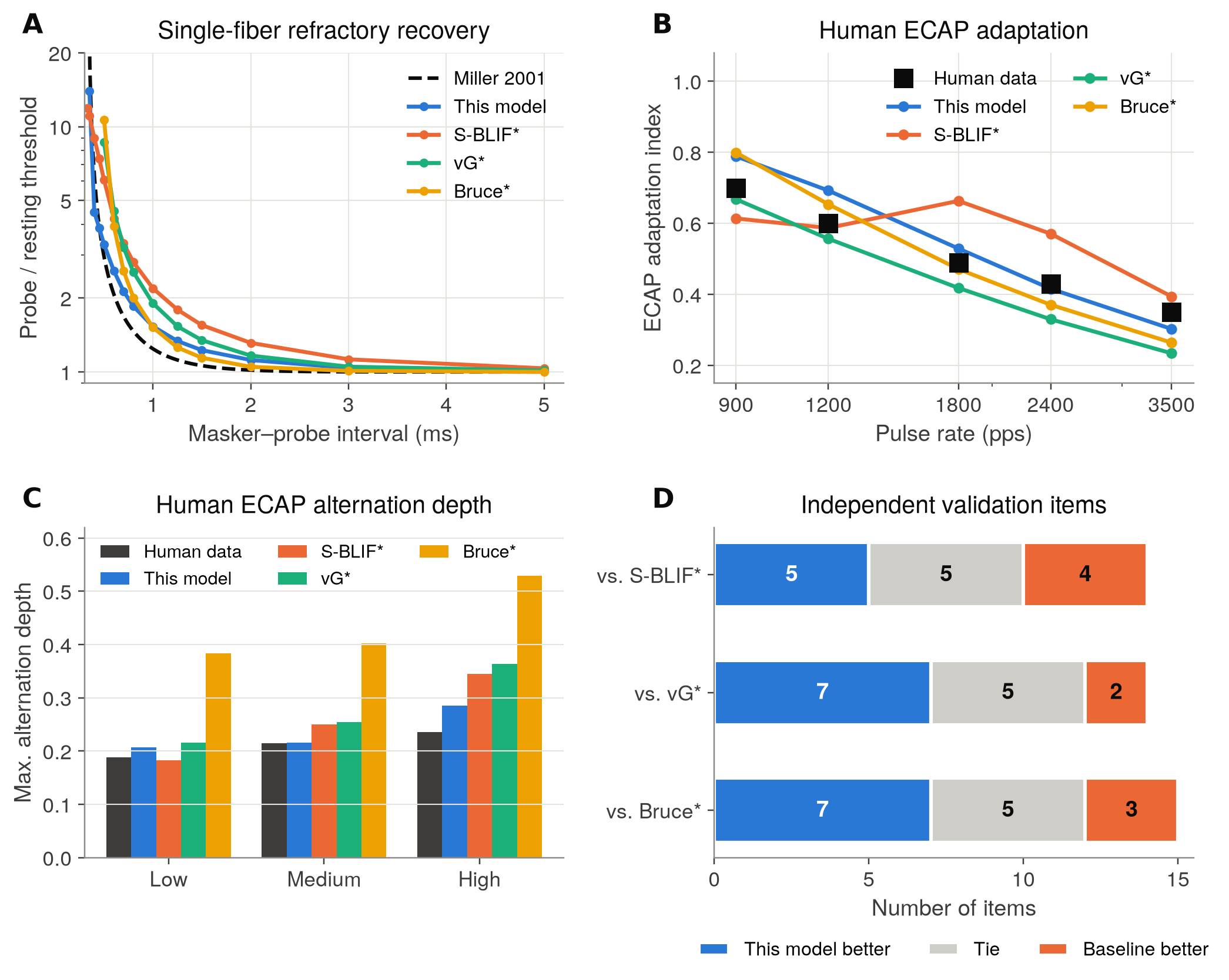}
\caption{Same-protocol comparison with three published models. (A) Single-fiber refractory recovery. (B) Human ECAP adaptation index. (C) Human ECAP maximum alternation depth. (D) Item scores on independent validation items.}
\label{fig:baselines}
\end{figure*}

Fig.~\ref{fig:baselines}D summarizes the scores. On independent validation items our model is better than S-BLIF*, vG*, and Bruce* on 5, 7, and 7 items and worse on 4, 2, and 3, with the rest tied; over all comparable items the scores are 12:4, 9:6, and 9:7 (Table~\ref{tab:compare}). The items won by the baselines among all comparable items include the four calibration targets C1--C4, which the single-pulse cores of vG* and Bruce* match exactly through analytical relations, giving nearly zero error.

The advantage of our model is concentrated at the population ECAP level. Its errors on the human ECAP adaptation index (0.064) and alternation depth (0.031) are the smallest of the four models; the latter is about half that of S-BLIF*, 40\% of vG*, and 13\% of Bruce* (Fig.~\ref{fig:baselines}B,~C). Bruce*, which lacks adaptation, alternates too deeply, showing that adaptation substantially damps alternation. For S-BLIF* at low level and a 0.3-ms interval, the probe ECAP grows to 1.5 times the unmasked value, opposite to the strong short-interval suppression in human data, because its active facilitation element remains effective during refractoriness. At the single-fiber level, vG* and Bruce* use fixed latency jitter and reach a vector strength of only 0.86 at 800\pps, whereas the jitter of our model arises from the initiation mechanism and yields stronger phase locking at low rates; they also lack subthreshold facilitation and cannot reproduce biphasic facilitation. On the other hand, vG* also reproduces subthreshold masking through cumulative per-pulse accommodation, indicating that ``subthreshold stimulation slowly raises the threshold'' can be realized in different forms.

\subsection{Accuracy and Speed of the Reduced Model}
\begin{figure*}[!t]
\centering
\includegraphics[width=0.86\textwidth]{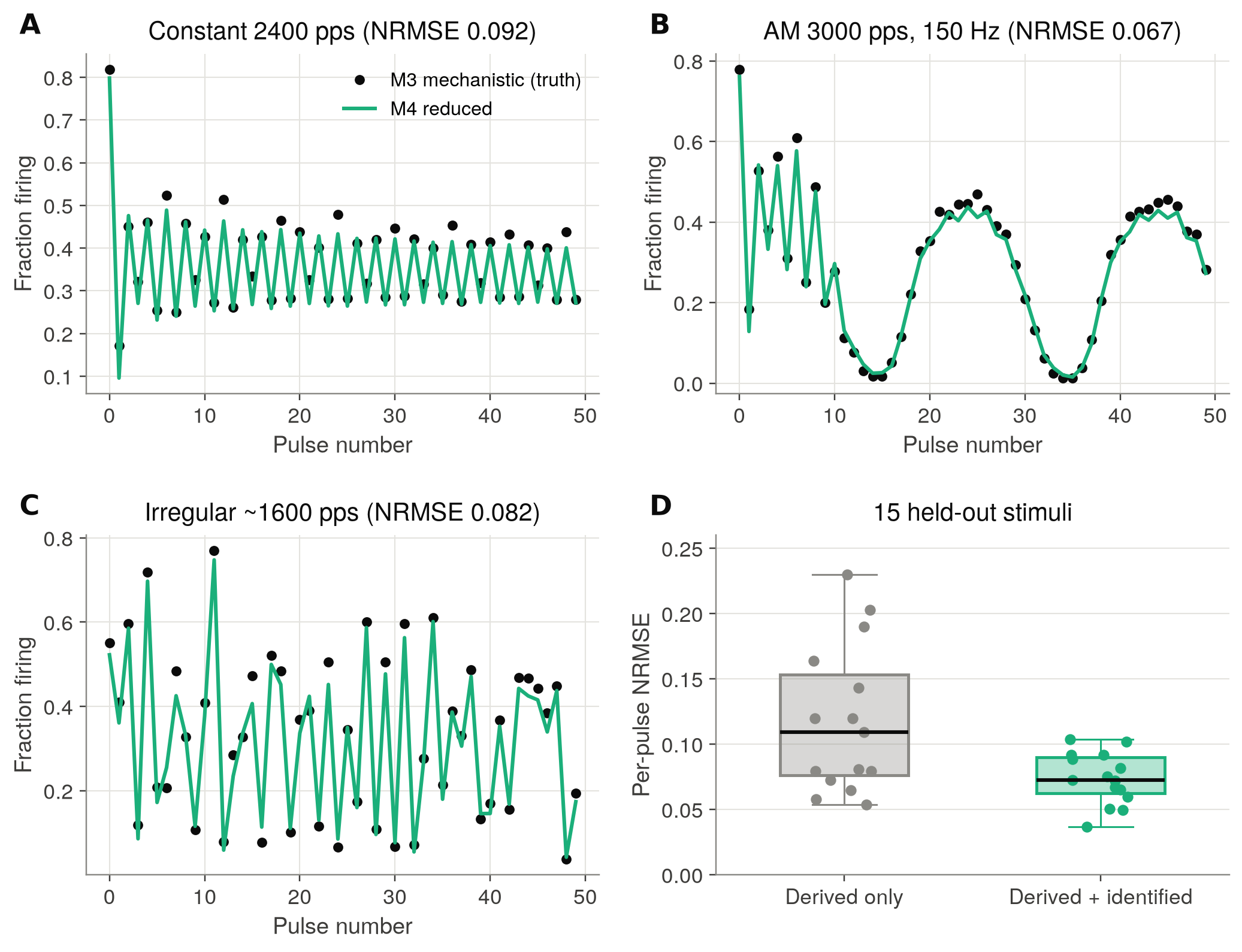}
\caption{Prediction of the mechanistic model M3 by the reduced model M4 on held-out stimuli. (A)--(C) Per-pulse responses to three stimulus types. (D) Error distribution on 15 held-out stimuli before and after identification of the five global gains.}
\label{fig:reduced}
\end{figure*}

On the 15 stimuli never used for identification, the median NRMSE of M4 with respect to the per-pulse response of M3 is 0.072, the median NRMSE of the 0.5-ms PSTH is 0.078, and the largest error is 0.104 (Fig.~\ref{fig:reduced}). With the derived component functions alone, without identified gains, the median is 0.109 and the maximum 0.23; identifying the five gains lowers the error by about one third. Examples of constant-amplitude, amplitude-modulated, and irregularly timed stimuli show that M4 reproduces not only per-pulse alternation and adaptation but also rapid changes caused by the modulation envelope and irregular intervals (Fig.~\ref{fig:reduced}A--C).

M4 processes a 60-ms stimulus in about 0.05~s (4 threads), whereas M3 needs about 0.62~s with 1000 fibers $\times$ 10 repetitions on 128 cores, so M4 is about 400 times faster in CPU time. More importantly, M4 yields the expected response in one evaluation together with exact gradients with respect to pulse amplitudes and model parameters, while M3 provides only noisy estimates from many repeated simulations. This makes the encoder training and patient identification below feasible.

\subsection{Application: Closed-Loop Personalized Encoding}
In hearing restoration, encoding can be posed as a control problem: the encoder maps sound to per-pulse amplitudes, the plant is the patient's local auditory-nerve population, and the goal is a neural response close to that of normal hearing. We stimulate one electrode with characteristic frequency 1~kHz at 1800\pps; the target output is generated by a simplified normal-hearing auditory-nerve model (gammatone filter, inner hair cell, saturating rate, and two-time-scale adaptation). The training set contains 56 vowels, amplitude-modulated tones, and syllable pairs; the test set contains 6 held-out sounds with unseen fundamental frequencies, vowels, and levels. To represent inter-patient variability, a nominal patient and five virtual patients VP1--VP5 differ in threshold offset, threshold spread, refractory scale factor $\lambda$ (reflecting neural health), and RS coefficient of variation.

The loop has three steps. First, clinical ECAP measurements (growth function, masker--probe recovery, 13-pulse trains) are simulated on each patient's mechanistic model M3 with measurement noise of 0.02, and the T and C levels are read from the growth function. Second, with M4 as forward model, patient parameters are identified from these measurements by Nelder--Mead. Third, a causal convolutional neural-network encoder is trained on the nominal patient's M4 and then fine-tuned on the identified patient model to obtain a personalized encoder. The training loss is the normalized mean-square error plus 0.5 times $(1-r)$, where $r$ is the correlation coefficient; the former constrains rate amplitude and the latter envelope shape. All final scores are computed on each patient's mechanistic model M3, not on the M4 used for training, so that the model-to-reality gap is included.

\begin{figure*}[!t]
\centering
\includegraphics[width=0.86\textwidth]{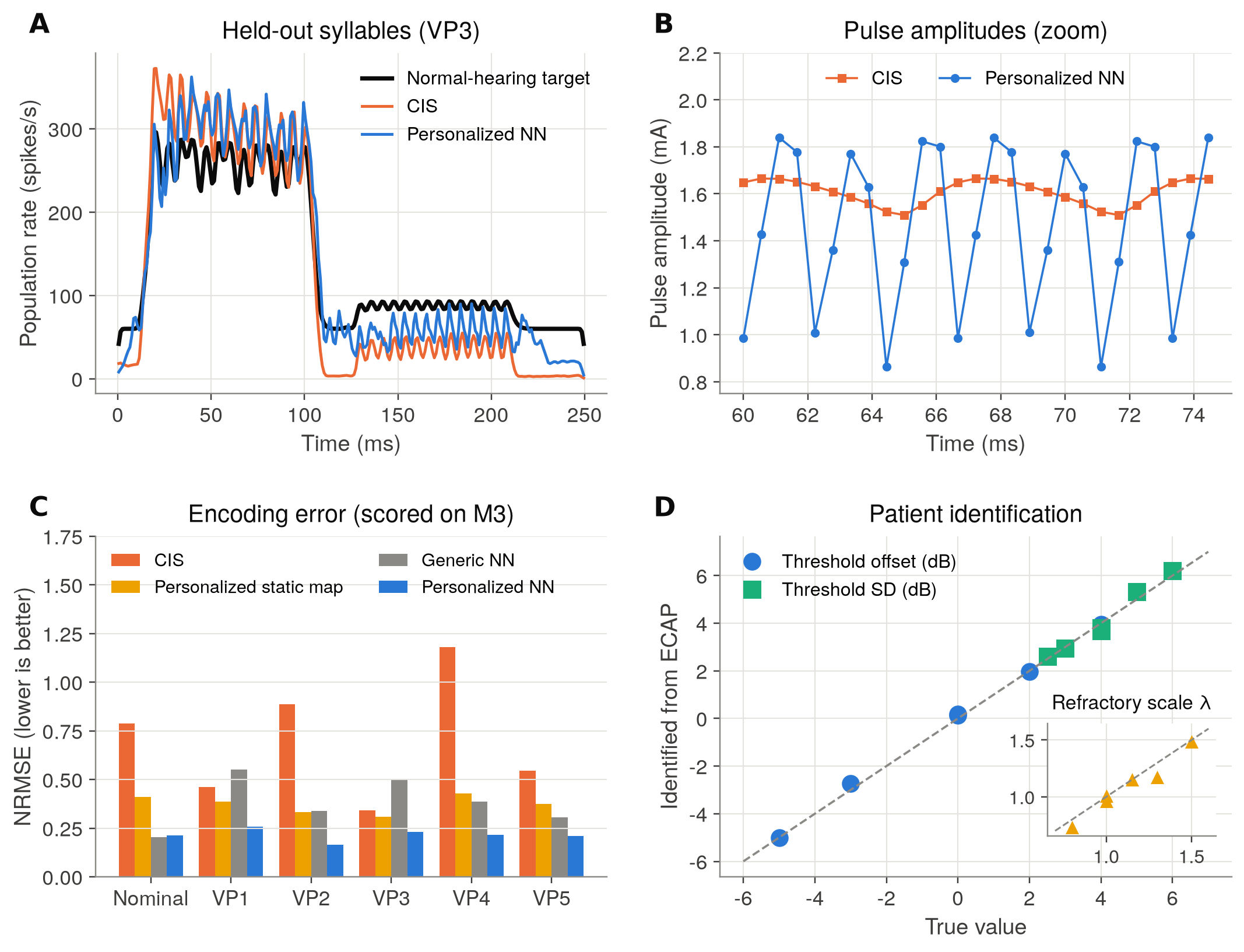}
\caption{Closed-loop personalized encoding (VP3 and all virtual patients). (A) Population rate for held-out syllables. (B) Pulse amplitudes of CIS and of the personalized encoder. (C) Encoding error of each patient on the mechanistic model M3. (D) Patient parameters identified from simulated ECAP measurements versus true values; the inset shows the refractory scale factor $\lambda$.}
\label{fig:encoder}
\end{figure*}

\begin{table}[!t]
\caption{Encoding Error on Held-Out Sounds (Mean of Six Patients, Scored on M3)}
\label{tab:encoder}
\centering\footnotesize
\begin{tabular}{@{}lcc@{}}
\toprule
Encoder & NRMSE & $r$\\
\midrule
CIS (patient T/C levels) & 0.700 & 0.937\\
Personalized static map & 0.373 & 0.919\\
Generic neural-network encoder & 0.382 & 0.887\\
\textbf{Personalized neural-network encoder} & \textbf{0.216} & \textbf{0.905}\\
Encoder with true parameters (upper bound) & 0.212 & 0.904\\
\bottomrule
\end{tabular}
\end{table}

ECAP-based identification recovers the patient parameters accurately (Fig.~\ref{fig:encoder}D): threshold-offset errors are at most 0.3~dB, threshold-spread errors at most 0.35~dB, and the refractory scale factor $\lambda$ is within 0.08 for five of the six patients. The RS coefficient of variation is not identifiable from these measurements, but it has little effect on encoding.

Table~\ref{tab:encoder} and Fig.~\ref{fig:encoder}C give the encoding results. CIS maps the envelope linearly onto current between the patient's T and C levels, so the rate amplitude mismatches the target badly (NRMSE 0.70). The personalized encoder lowers the error to 0.216, about 69\% below CIS, while keeping a correlation of 0.905. Compared with a static map that is also personalized but has no temporal memory (0.373), the error is a further 42\% lower, showing the value of exploiting stimulus history: the encoder learns, on its own, to alternate pulse amplitudes (Fig.~\ref{fig:encoder}B), waiting with a lower pulse for the fibers excited by the previous pulse to recover and thereby actively exploiting refractoriness. Personalization is also necessary: the generic encoder trained on the nominal patient reaches errors of 0.31--0.55 on the other patients, whereas fine-tuning on the ECAP-identified models brings them back to 0.17--0.26, practically the same as with the true parameters (0.212). The prediction error of M4 with respect to M3 is 0.11--0.12, smaller than the differences between encoders, so conclusions obtained on M4 transfer to M3.

\subsection{Numerical Convergence and Robustness}
To confirm that the results do not depend on numerical settings, we examined the time step and the population size (Tables~\ref{tab:dt} and~\ref{tab:N}). Relative to $h = 1\us$, halving the step changes threshold, RS, latency, and population ECAP metrics by less than 2\%, so 1\us\ is converged; doubling it raises the threshold by 5.3\% and lowers the alternation depth by 8.3\%, which is not acceptable. Jitter is the only quantity sensitive to the step, with a numerical uncertainty of about 15\%.

\begin{table}[!t]
\caption{Effect of the Time Step (25/8/25-\si{\micro\second} Biphasic Pulses, Change Relative to $h = 1\us$)}
\label{tab:dt}
\centering\footnotesize
\setlength{\tabcolsep}{4pt}
\begin{tabular}{@{}lcccccc@{}}
\toprule
Step & Thr. & RS & Latency & Jitter & Depth & Adapt.\\
\midrule
0.5\us & $-0.4$\% & $+0.8$\% & $+0.1$\% & $+15$\% & $+1.8$\% & 0.0\%\\
2\us & $+5.3$\% & $-0.7$\% & $+0.5$\% & $+0.8$\% & $-8.3$\% & $-1.4$\%\\
\bottomrule
\end{tabular}
\\[2pt]\raggedright\scriptsize Depth: alternation depth at 1800\pps; Adapt.: adaptation index.
\end{table}

\begin{table}[!t]
\caption{Effect of Population Size (Eight Independently Sampled Heterogeneous Populations per $N$, Mean $\pm$ SD)}
\label{tab:N}
\centering\footnotesize
\begin{tabular}{@{}rcc@{}}
\toprule
$N$ & Alternation depth & Adaptation index\\
\midrule
50 & $0.248 \pm 0.054$ & $0.488 \pm 0.051$\\
100 & $0.217 \pm 0.038$ & $0.506 \pm 0.028$\\
300 & $0.200 \pm 0.038$ & $0.509 \pm 0.018$\\
1000 & $0.215 \pm 0.017$ & $0.498 \pm 0.010$\\
3000 & $0.211 \pm 0.011$ & $0.503 \pm 0.006$\\
\bottomrule
\end{tabular}
\end{table}

Beyond $N = 100$ the mean ECAP metrics hardly change, and at $N = 1000$ the spread across samples is smaller than the error in the comparison with human data. Notably, with few fibers the alternation depth varies by $\pm 0.04$--0.05 across samples even when the parameter distributions are identical, which offers one possible explanation for the inter-ear differences seen in human ECAPs, e.g., ears with poorer neural survival have fewer excitable fibers.

The refractory parameters are the least certain part of the calibration because they come from cat single-fiber data. When $t_{\mathrm{abs}}$ and $\tau_r$ are both multiplied by a scale factor $\lambda$ between 0.75 and 1.5, the qualitative patterns of alternation, adaptation, and the stochastic state persist, and only the corresponding pulse rates shift: the medium-level ECAP recovery time constant increases from 0.52 to 1.38\ms, and the rate of maximum alternation at the medium level moves from 2400\pps\ ($\lambda \le 1$) to 1200\pps\ ($\lambda = 1.5$). At $\lambda = 1.25$ the recovery time constant is 1.05\ms\ and the rates of maximum alternation at the three levels are 1200/1800/1800\pps, closer to the human 1175--1350\pps. The qualitative conclusions are therefore robust to this parameter, and $\lambda$ is precisely the patient parameter that can be identified from the ECAP recovery curve in the closed-loop application.

\section{Discussion}
The results point to a division of labor among mechanisms. Stimulus history (refractoriness, facilitation and accommodation, and adaptation) determines how each fiber responds to a pulse given its past, whereas the distribution of thresholds across fibers determines which fibers are available at each pulse and thereby shapes the population pattern. The ablation shows that ECAP alternation is mainly a heterogeneity phenomenon: refractoriness is necessary, but without a continuous threshold distribution it produces synchronous beating rather than the steady, decaying alternation seen in humans. This also explains why a model can match single-fiber refractory recovery well and still miss the human ECAP patterns, and why ECAP pulse-train measurements carry information about the patient-specific threshold spread and refractory scale that the closed-loop application exploits.

\emph{Limitations and future work.} The single-fiber parameters come from cats; human auditory-nerve fibers are longer and often degenerated, and temporal parameters such as refractoriness may differ. We partly addressed this through the sensitivity analysis of the refractory scale factor $\lambda$ and through patient identification; a next step is to calibrate this parameter directly on human ECAP recovery data. The model does not include the spatial distribution of the intracochlear field or interactions among electrodes, and the shape of the ECAP unit response is assumed. Within the single-electrode boundary the field enters only through the coupling gains and the threshold distribution; the membrane equation is linear in the input current, so a multi-electrode extension replaces $g_i I(t)$ by $\sum_j g_{ij} I_j(t)$, with $g_{ij}$ identifiable from clinical spread-of-excitation measurements. In the closed-loop encoding, the virtual patients belong to the same model family as the training model, and the target comes from a simplified normal-hearing model. Future work should couple a more complete auditory-periphery model, test the encoder under multi-electrode conditions, and ultimately validate it with ECAP measurements and perceptual experiments in real patients.

\section{Conclusion}
We built a family of models of the local auditory-nerve population under one CI electrode, from single fiber to population and from a stochastic mechanistic model to a differentiable reduced model, tested it at the single-fiber, population, and human ECAP levels, and applied it to closed-loop personalized encoding. The main findings are as follows.
\begin{enumerate}
\item \emph{One parameter set describes both single-fiber statistics and human ECAP pulse-train patterns.} The stochastic EIF fiber with a four-component dynamic threshold, calibrated only on cat single-fiber statistics with all six targets within 4\%, reproduces without refitting the level dependence of latency and jitter, increased stochasticity during refractoriness, facilitation followed by accommodation, rate adaptation, the loss of phase locking and rate saturation at high pulse rates, and subthreshold masking; as a heterogeneous population it reproduces human ECAP adaptation (errors $\le 0.09$) and alternation depth (0.21/0.22/0.29 versus 0.19/0.22/0.24).
\item \emph{Threshold heterogeneity is the main source of ECAP alternation, and the heterogeneous dynamic model cannot be simplified at clinical pulse rates.} Keeping only threshold heterogeneity produces alternation comparable to the full model, whereas RS and refractory differences produce almost none, contrary to the common attribution of ECAP alternation to refractoriness. At 900--3500\pps\ neither the static nor the homogeneous model meets the tolerances under any stimulus condition; both stimulus history and fiber heterogeneity are indispensable.
\item \emph{Among four models, ours performs best at the population ECAP level.} Under identical protocols and data, it beats S-BLIF*, vG*, and Bruce* by 5:4, 7:2, and 7:3 on independent validation items; its errors on human ECAP adaptation (0.064) and alternation depth (0.031) are the smallest of the four, and it correctly predicts ECAP suppression at short intervals and strong phase locking at low rates.
\item \emph{The differentiable reduced model enables gradient-based personalized encoding.} The per-pulse reduced model derived from the stochastic model has a median held-out error of 7.2\% at about 1/400 of the computational cost and provides exact gradients. In the closed loop from virtual patients through ECAP identification and personalized encoding to evaluation on the mechanistic model, the personalized encoder lowers the error with respect to the normal-hearing target from 0.70 (CIS) to 0.22, practically matching an encoder trained with the true patient parameters.
\end{enumerate}

\bibliographystyle{IEEEtran}
\bibliography{refs}
\end{document}